\documentclass[a4paper,conference]{IEEEtran}
\IEEEoverridecommandlockouts

\usepackage{cite}
\usepackage{amsmath,amssymb,amsfonts}
\usepackage{algorithmic}
\usepackage{graphicx}
\usepackage{textcomp}
\usepackage{xcolor}
\usepackage{array}
\usepackage[hyphens]{url}
\usepackage{csquotes}
\usepackage[font=footnotesize]{subcaption}
\usepackage{float}

\usepackage{caption}
\usepackage[a4paper, top=0.75in, bottom=1.05in, left=0.68in, right=0.68in]{geometry}
\def\BibTeX{{\rm B\kern-.05em{\sc i\kern-.025em b}\kern-.08em
    T\kern-.1667em\lower.7ex\hbox{E}\kern-.125emX}}
\IEEEpubid{\begin{minipage}{\textwidth}\begin{scriptsize}
Published as: 2026 Int. Conf. on Sustainable Engineering and Digital Innovation (ICSEDI), pp.~1--6. DOI: 10.1109/ICSEDI66420.2026.11568389\\
\copyright~2026 IEEE. Personal use of this material is permitted. Permission from IEEE must be obtained for all other uses, in any current or future media, including reprinting/republishing this material for advertising or promotional purposes, creating new collective works, for resale or redistribution to servers or lists, or reuse of any copyrighted component of this work in other works.
\end{scriptsize}\end{minipage}}

\begin{document}

\title{CARBONARA: Biomass Carbon Removal Verification Platform}

\author{
\IEEEauthorblockN{Richard Marko, Kristína Okasová}
\IEEEauthorblockA{\textit{Faculty of Informatics and Information Technologies}\\
\textit{Slovak University of Technology in Bratislava}\\
Bratislava, Slovakia\\
\{richard.marko, xokasova\}@stuba.sk}
\and
\IEEEauthorblockN{Peter Vodal, Silvia Vodalová}
\IEEEauthorblockA{\textit{Tempesta s.r.o.}\\
Bratislava, Slovakia\\
\{peter.vodal, silvia.vodalova\}@hempbona.eu}
}

\maketitle

\begin{abstract}
We present an MRV platform that connects carbon buyers with hemp farmer associations via satellite-enabled monitoring, reporting, and verification. In contrast to soil carbon approaches, we estimate biomass (stalk) carbon per field. Monitoring uses automated parcel detection and weekly imagery; verification combines NDVI time series and RGB composites to confirm crop presence and phenology; reporting aggregates per field and per-association carbon stored in harvested hemp stalk biomass. Our carbon calculation follows literature on hemp straw yields and carbon content of fibre/shive fractions, translating dry-matter yield to stored carbon and CO$_2$e per hectare with uncertainty bounds. A pilot indicates the feasibility of weekly updates and investor-facing dashboards, supporting scalable, transparent nature-based removals. 
\end{abstract}

\begin{IEEEkeywords}
Industrial hemp, above-ground biomass, carbon storage, satellite images, NDVI, MRV
\end{IEEEkeywords}

\section{Introduction}
The resurgence of hemp cultivation has unveiled its various applications. In addition to its fiber (textiles), seeds and oil (nutrition), and cosmetic uses, hemp holds promise as a contributor to climate mitigation \cite{ref1,ref2,ref3}. The European Commission reports that one hectare of hemp can sequester roughly 9--15~t CO$_2$ within a five-month growth cycle \cite{ref4}. 

Most MRV projects focus on soil carbon, where measurement, spatial variability, and permanence are major challenges. Hemp, however, stores significant amounts of carbon in its stalk biomass, which can be quantified with less uncertainty using crop yields. Clear separation between soil and biomass carbon is important: soil carbon may increase or decrease over years, while stalk carbon is fixed in harvestable biomass and can be channelled into long-lived products.

We propose a platform grounded in three principles: monitoring, reporting, and verification (MRV). Monitoring is facilitated through satellite imagery provided by the Planet API, enabling regular acquisition over supported fields \cite{ref18}. Advanced remote-sensing techniques and canopy-structure proxies can further aid biomass plausibility checks where applicable \cite{ref5,ref6,ref7}. Unlike soil-focused approaches, our verification and reporting target carbon stored in harvested hemp stalk biomass. We compute field-level estimates from straw yield and literature-based carbon fractions of hemp fibre/shive/dust \cite{ref20}, cross-checked against NDVI dynamics and visual evidence (RGB). We then aggregate to association and platform levels.

\textbf{Contributions:} (i) a biomass-focused MRV platform tailored to hemp farmer associations and carbon buyers; (ii) a transparent stalk-carbon accounting method with uncertainty bounds; (iii) a verification pipeline combining weekly satellite monitoring, NDVI time series, and investor-facing evidence views.

\section{Background}
\subsection{Hemp potential and market context}
\begin{figure}[t]
\centering
\includegraphics[width=\linewidth]{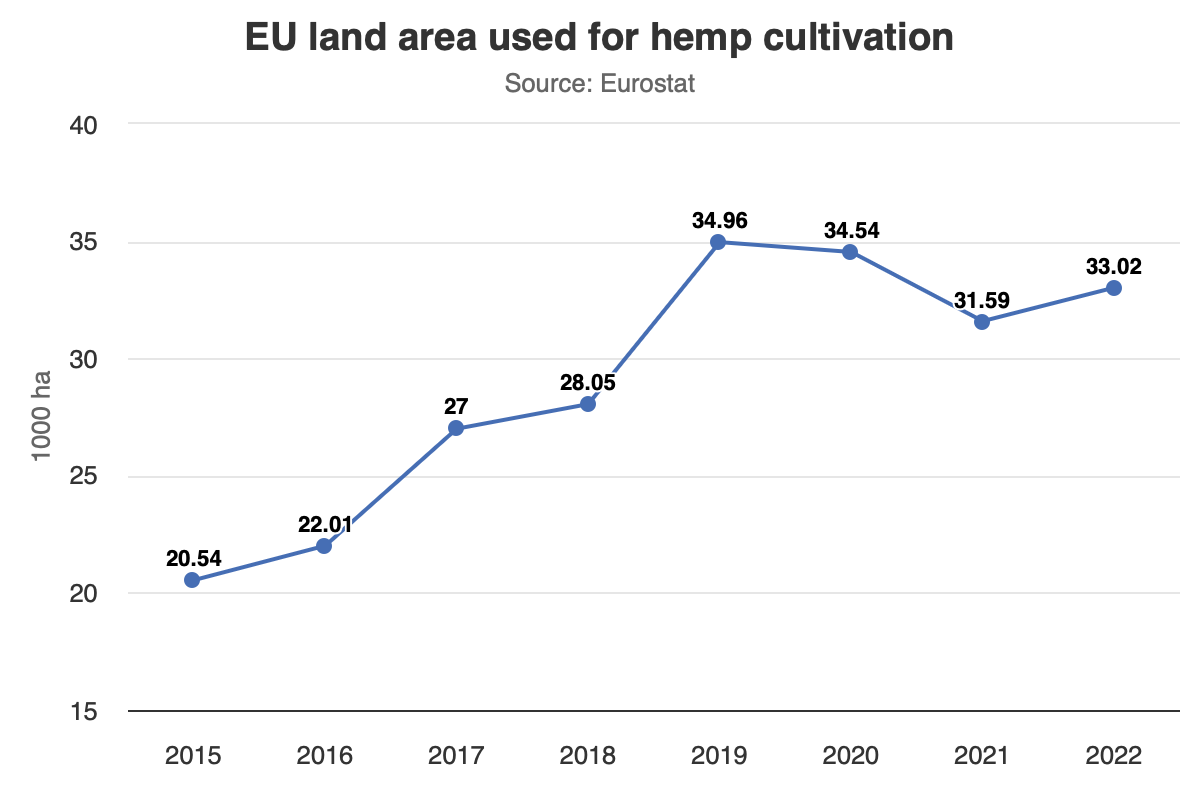}
\caption{Increase of hemp cultivation area in the EU (ha) from 2015 to 2022.}
\label{fig:hemp_increase}
\end{figure}

Hemp cultivation is growing worldwide. In the EU it increased from 20{,}540~ha (2015) to 33{,}020~ha (2022), see Figure~\ref{fig:hemp_increase}. Beyond industrial uses, hemp offers environmental benefits through biogenic carbon storage in biomass \cite{ref1,ref2,ref3,ref4}. Reported cultivation emissions depend on management and climate regime, but hemp is widely considered a promising low-input crop in climate and bioeconomy strategies \cite{ref11}.

Industrial hemp (\emph{Cannabis sativa} L.) is a versatile annual crop (often reaching 1--5~m) with a broad set of downstream applications. Beyond fibre and seed/oil markets, hemp can be used in construction materials (e.g., hemp--lime composites/hempcrete, hemp wool, fibre-board insulation) and as a raw material for paper, while typically requiring comparatively low inputs \cite{ref1,ref2}.

\subsection{Related MRV platforms and positioning}
Carbon MRV platforms vary in scope. Boomitra targets soil carbon using global soil samples and satellite data with ML \cite{ref13}. Agreena promotes regenerative practices and satellite MRV on European farms \cite{ref14}. Puro.earth supports engineered and bio-based removals via certification and a marketplace \cite{ref15}. Marvic defines MRV frameworks aligned with EU certification \cite{ref12}. Hemp-specific programs also exist (e.g., the Hemp Carbon Standard) \cite{ref16}, and associations such as HEMPSKA coordinate farmers and sector development \cite{ref17}.

\begin{table*}[t]
\caption{Comparison of selected MRV platforms and approaches}
\label{tab:mrv_comparison}
\centering
\setlength{\tabcolsep}{6pt}
\renewcommand{\arraystretch}{1.15}
\begin{tabular}{|l|l|p{6.7cm}|l|}
\hline
\textbf{Platform} & \textbf{Primary focus} & \textbf{Evidence sources} & \textbf{Update frequency} \\
\hline
Boomitra & Soil carbon & Soil samples, satellite data, ML models & Annual / multi-year \\
\hline
Agreena & Soil carbon & Satellite imagery, farm practice data & Seasonal \\
\hline
Hemp Carbon Standard & Hemp (mixed) & Reported yields, audits, remote sensing & Seasonal \\
\hline
\textbf{CARBONARA} & \textbf{Hemp biomass} & \textbf{Weekly satellite imagery, NDVI time series, reported yields} & \textbf{Weekly} \\
\hline
\end{tabular}
\end{table*}

In contrast to soil-centered MRV, our work focuses on above-ground hemp stalk biomass carbon with investor-facing transparency for smaller farmers and associations. This design choice yields (i) clear, harvest-aligned accounting inputs (dry-matter straw yields), (ii) simpler uncertainty communication, and (iii) fast, parcel-level evidence updates through weekly imagery. Table~\ref{tab:mrv_comparison} compares selected MRV platforms and highlights the positioning of CARBONARA in terms of accounting focus, evidence sources, and monitoring cadence.

\section{Solution Design}
\begin{figure}[t]
\centering
\includegraphics[width=\linewidth]{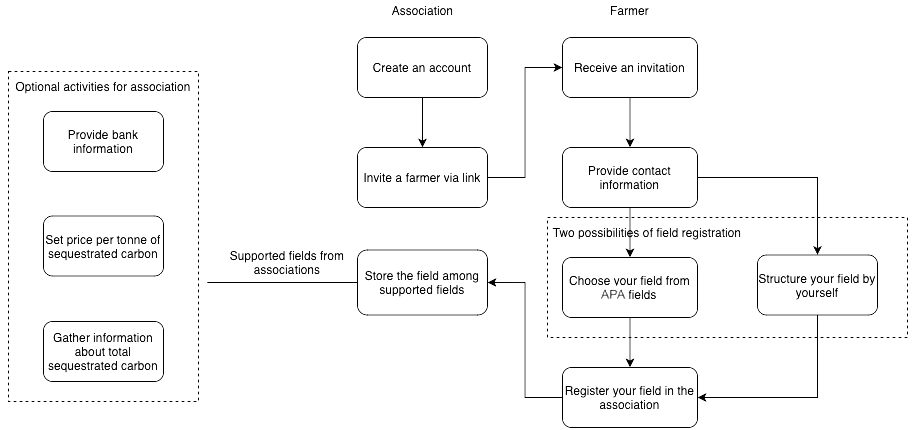}
\caption{Solution design illustrating user roles and MRV flows between associations, farmers, and carbon buyers.}
\label{fig:solution_design}
\end{figure}

The platform connects associations of hemp farmers with carbon buyers. Key requirements are transparent MRV and investor-grade evidence of crop presence and growth to support purchases of negative emissions claims. We acquire registered hemp fields (e.g., from a paying agency registry), order satellite images at regular intervals, and compute RGB and NDVI layers. At season end, we convert field-level straw yield (dry matter) to carbon stored in stalk biomass (Section~\ref{sec:impl}). Figure~\ref{fig:solution_design} illustrates the overall solution design, including user roles and MRV data flows between farmer associations, individual farmers, and carbon buyers.

\subsection{Field sources and user roles}
In practice, the platform ingests parcels from official registries where available (e.g., in Slovakia from the Agricultural Paying Agency registry\footnote{https://www.apa.sk}) and allows associations to link those parcels to invited farmers. Associations maintain profiles, optionally set indicative prices per tonne of CO$_2$e, and can provide structured evidence for auditing (e.g., signed yield declarations or weighbridge tickets). Farmers register via association links and either select registered parcels or digitize field boundaries on a map when registry data are unavailable. Carbon buyers create accounts, browse supported regions/associations, purchase negative-emission claims, and inspect parcel-level evidence (RGB composites and NDVI time series) alongside the reported carbon calculations.

\subsection{Cloudy-season handling and ``verification pending''}
Our pipeline prioritizes conservative crediting over optimistic inference. If the evidence is insufficient (e.g., persistent cloud cover during a key phenophase), a parcel is marked \emph{verification pending} until a suitable scene arrives or structured ground evidence is provided by the association. Importantly, \emph{verification pending} is a visibility and issuance state, not a penalty: credits are issued only when evidence meets the MRV threshold, and valid yield/harvest evidence can still be recognized once data are available.

Examples of acceptable association-provided ground evidence include: (i) geotagged smartphone photos of the parcel at specified dates, (ii) signed harvest/yield declarations, (iii) scanned weighbridge tickets or delivery notes from processors, and (iv) association-level aggregation logs linking parcel IDs to harvest batches. These artifacts can be stored and audited alongside satellite evidence to reduce delays without sacrificing conservativeness.

\section{Implementation and Evaluation}\label{sec:impl}
CARBONARA implements end-to-end MRV with weekly satellite ingestion, image selection by cloudiness thresholds, and storage of multi-representation rasters (TIFF, RGB, NDVI). Figure~\ref{fig:satellite_service} shows the satellite frontend; Figure~\ref{fig:representations} illustrates NDVI and RGB representations used for verification.

\subsection{Carbon estimation from hemp stalk biomass}
\begin{enumerate}
\item \textbf{Scope.} We estimate biomass carbon in harvested hemp stalks (not soil carbon). The carbon accounting in this paper applies to industrial hemp grown for stalk biomass, for which literature provides representative stalk yields and carbon fractions. Low-stature hemp varieties and production modes where stalk biomass yield is not reported or cannot be normalized to dry matter (e.g., seed- or flower-oriented systems) are treated as \emph{not eligible} for CO$_2$e crediting in CARBONARA and are therefore not offered to investors.
Literature reports typical straw yields around $Y_{\mathrm{straw}}\approx 7.8$~t DM/ha for EU-listed cultivars, with mechanical processing producing roughly 30\% fibres, 55\% shives, 15\% dust. Carbon contents are about 0.38~kg~C/kg (fibres), 0.41~kg~C/kg (shives), and 0.39~kg~C/kg (dust) \cite{ref20}. These imply an average carbon fraction $f_C$ of $\approx 0.40$--$0.41$ across stalk fractions.

\item \textbf{Method.} For a field $i$, let $Y_{\mathrm{straw},i}$ be dry-matter straw yield (t/ha). We compute:
\begin{equation}
C_i~[\mathrm{t~C/ha}] = Y_{\mathrm{straw},i}\cdot f_C,
\label{eq:carbon}
\end{equation}
\begin{equation}
\mathrm{CO}_{2\mathrm{eq},i}~[\mathrm{t/ha}] = 3.667 \cdot C_i .
\label{eq:co2}
\end{equation}
Combining (1)--(2) yields:
\[
\mathrm{CO}_{2\mathrm{eq},i} = 3.667 \cdot Y_{\mathrm{straw},i} \cdot f_C.
\]

For reader orientation, using a representative EU stalk yield of $Y_{\text{straw}}\approx 7.8$~t~DM/ha and $f_C\approx 0.40$ implies $\approx 11.4$~t~CO$_{2\mathrm{eq}}$/ha stored in stalk biomass.

We adopt $f_C=0.40$--$0.41$ following \cite{ref20} and communicate uncertainty bounds (including EC guidance ranges \cite{ref4}) in investor-facing reporting.

\item \textbf{Inputs and cross-checks.} $Y_{\mathrm{straw},i}$ can be (i) provided by associations (post-harvest), (ii) inferred from local records, and (iii) consistency-checked via remote-sensing signals (NDVI peak / seasonal integral) drawing on established NDVI-to-yield/LAI relationships \cite{ref8,ref5,ref7}. Parcels whose seasonal NDVI integral is unusually low relative to local peers are flagged for review, and dashboards display such flags to avoid over-crediting based on questionable inputs.
\end{enumerate}
\subsection{Operational monitoring details (satellite sources and fusion)}
Remote sensing is central to our MRV. For regional-scale, intra-season information, sensors such as MODIS or AVHRR offer high revisit frequency but their spatial resolution (250--1000~m) is insufficient for parcel-level verification in heterogeneous landscapes. Conversely, Landsat and Sentinel provide higher spatial detail at the expense of revisit; in practice, we rely on week-level compositing and strict quality filtering (cloud masks and view geometry) to ensure regular updates over monitored parcels \cite{ref5,ref7}.

Purely optical data can be limiting for biomass/structure assessment under cloud cover or in mixed pixels. Full-waveform LiDAR enables vertical canopy structure estimation and has been used for global canopy/biomass analyses, yet coverage is sparse (footprint sampling) and time-limited \cite{ref6}. NASA's Global Ecosystem Dynamics Investigation (GEDI) mission provides spaceborne full-waveform LiDAR observations for vegetation structure analysis, though coverage is footprint-sampled and geographically limited \cite{ref22}. Where available, we use canopy-structure proxies as weak priors to inform consistency checks, while keeping core verification anchored in multi-spectral indicators and association-reported yields.

To mitigate the spatial--temporal trade-off in optical imagery, spatiotemporal fusion methods such as STARFM blend Landsat-scale spatial detail with MODIS-scale temporal cadence to produce synthetic, higher-frequency reflectance time series \cite{ref21}. While CARBONARA currently relies on high-cadence commercial optical imagery (Planet), these fusion approaches provide a pathway for future extensions and robustness when incorporating public Earth observation data.

\subsection{Vegetation indices for phenology and plausibility checks}
To capture crop stage and vigor, we rely on spectral vegetation indices computed from NIR and red bands. The Normalized Difference Vegetation Index (NDVI) is defined as
\begin{equation}
\mathrm{NDVI}=\frac{\mathrm{NIR}-\mathrm{RED}}{\mathrm{NIR}+\mathrm{RED}}.
\label{eq:ndvi}
\end{equation}
NDVI values range from $-1$ to $+1$ and correlate with green biomass and photosynthetic activity \cite{ref8,ref5,ref7}. Limitations include sensitivity to background soil and sparse canopies. We mitigate these issues by (a) time-series analysis (peak and seasonal integral rather than single dates), and (b) using soil-adjusted indices (e.g., SAVI) in early growth stages to reduce soil-background effects \cite{ref9}.

\subsection{Data quality, edge cases, and failure modes}
We classify imagery by quality tiers (clear, minor clouds, unusable). Only tiers meeting the verification threshold enter investor-facing views. Edge cases include: (i) persistent cloud cover during a critical phenophase, (ii) mixed pixels at parcel borders causing NDVI bias, and (iii) abrupt spectral artifacts due to illumination or sensor issues. Mitigations include temporal buffering (extending acceptable windows around key dates), border erosion (buffer-inset of parcel polygons for sampling), and robust statistics (median/trimmed means) over parcel pixels to limit outlier influence.

\subsection{Investor-facing evidence views}
\begin{figure*}[t]
\centering
\begin{subfigure}[t]{0.48\textwidth}
  \centering
  \includegraphics[width=\linewidth]{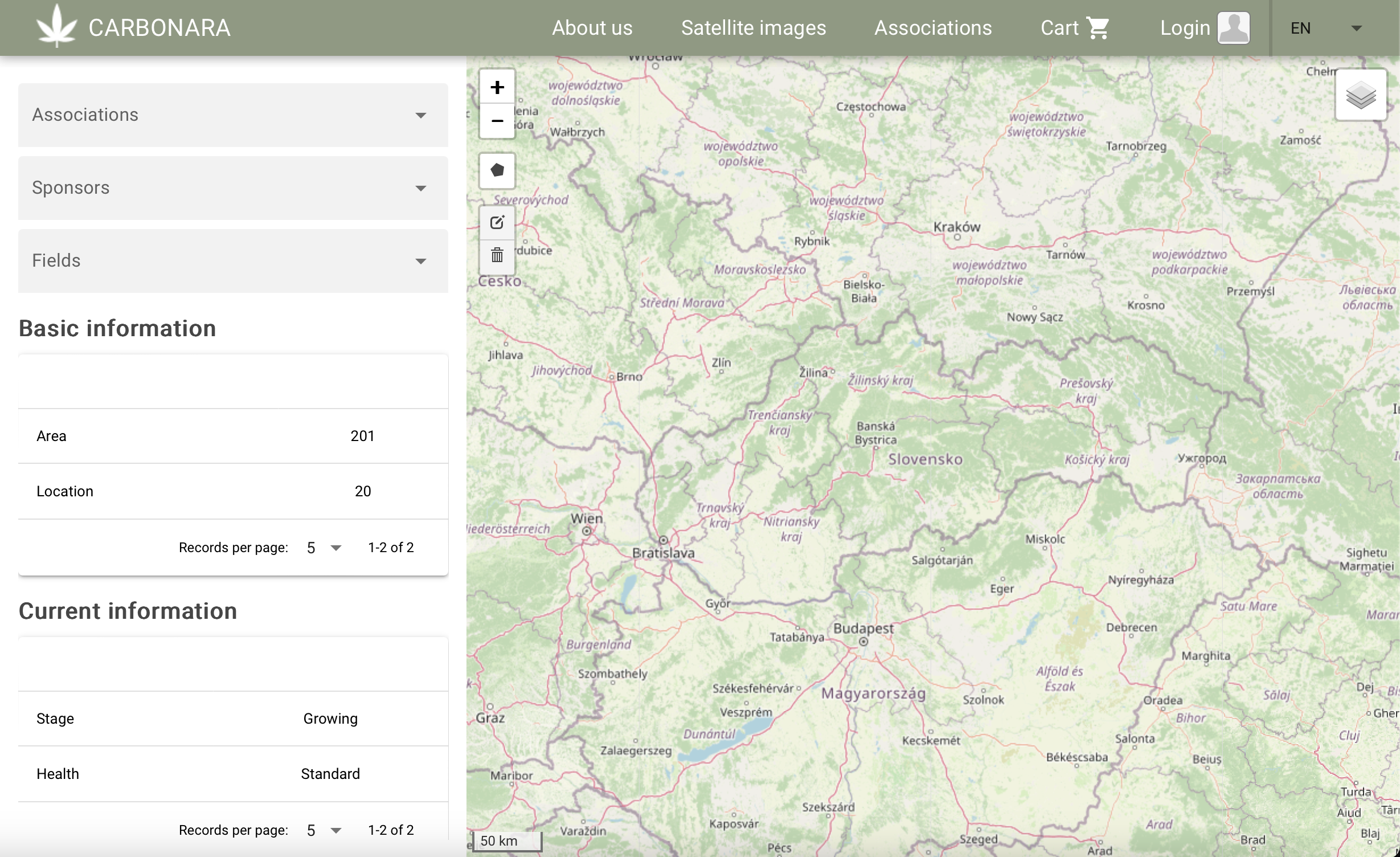}
  \caption{(a) OpenStreetMap overview of supported regions.}
  \label{fig:open_street_map}
\end{subfigure}
\hfill
\begin{subfigure}[t]{0.48\textwidth}
  \centering
  \includegraphics[width=\linewidth]{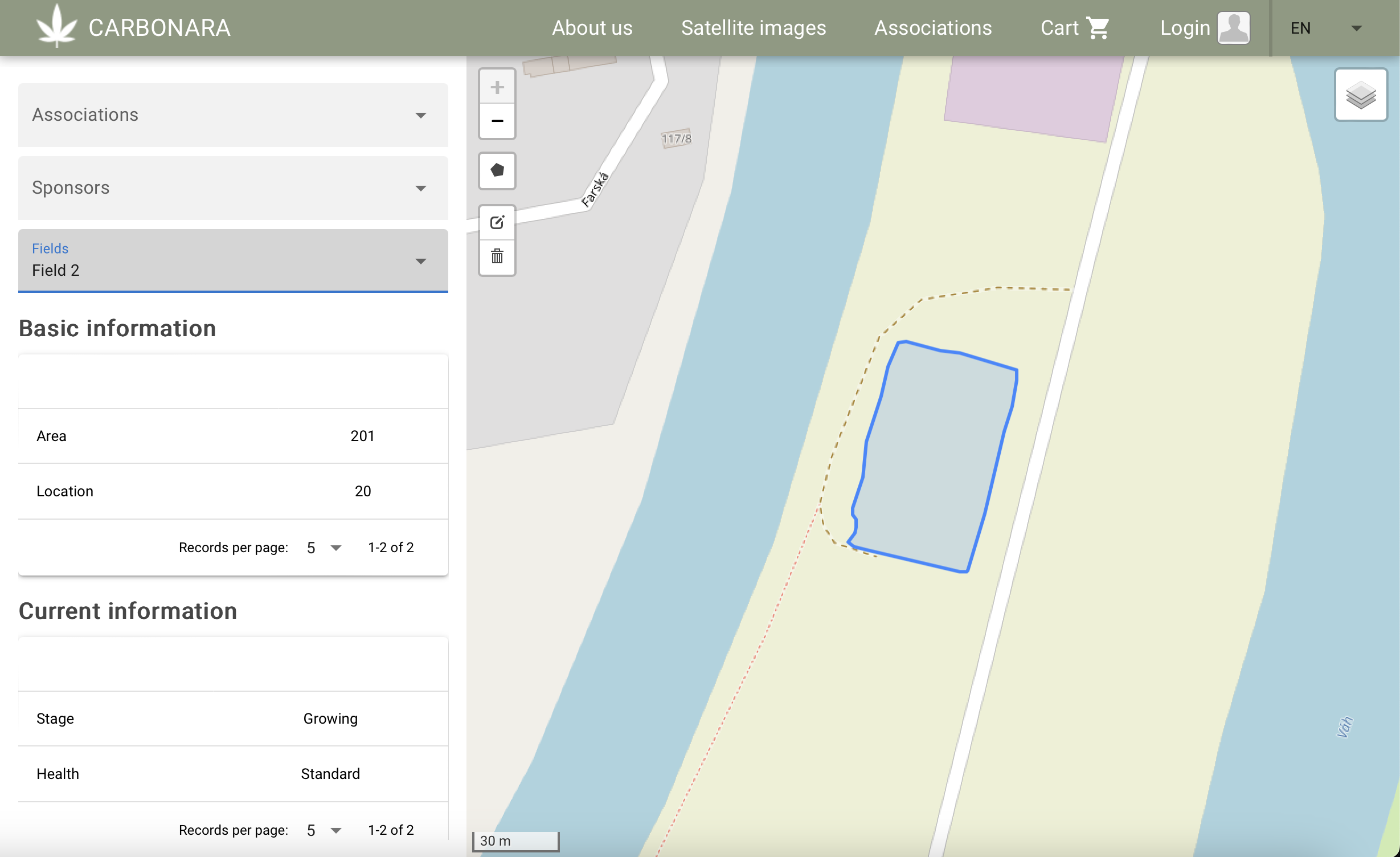}
  \caption{(b) Visualization of a selected hemp parcel polygon.}
  \label{fig:visualization_of_field}
\end{subfigure}
\caption{Satellite service frontend used by investors and associations for parcel selection and inspection.}
\label{fig:satellite_service}
\end{figure*}

\begin{figure*}[t]
\centering
\begin{subfigure}[t]{0.48\textwidth}
  \centering
  \includegraphics[width=\linewidth]{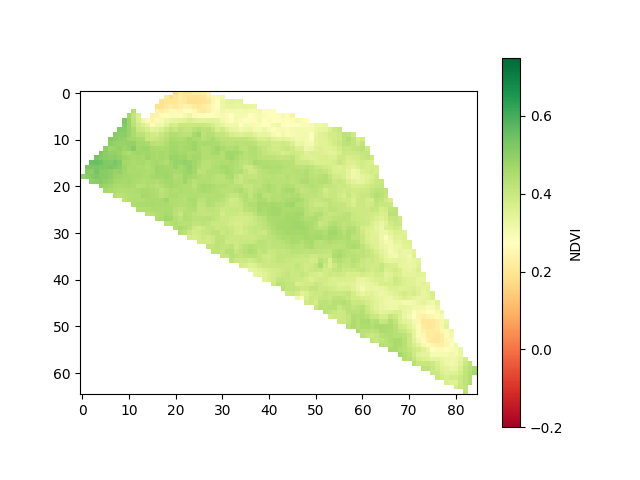}
  \caption{(a) NDVI visualization (normalized range $[-1,1]$; higher values indicate denser vegetation).}
  \label{fig:NDVI_representation}
\end{subfigure}
\hfill
\begin{subfigure}[t]{0.48\textwidth}
  \centering
  \includegraphics[width=0.7\linewidth]{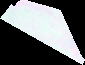}
  \caption{(b) RGB composite of the same scene for human-readable crop evidence.}
  \label{fig:visual_representation}
\end{subfigure}
\caption{Verification views: NDVI supports phenology/plausibility checks; RGB supports visual confirmation of crop presence.}
\label{fig:representations}
\end{figure*}

Investor-facing views are designed to make each credited claim auditable at the parcel level.
Investors can browse supported regions and associations, select individual parcels, and inspect an evidence trail consisting of (i) RGB composites for human-readable crop presence, (ii) NDVI time series and summary statistics for phenology plausibility, and (iii) metadata such as imagery dates and quality tiers.
The UI highlights parcel status (verified vs.\ verification pending) and flags anomalies (e.g., unusually low seasonal NDVI integrals relative to local peers) to prevent over-crediting.
For each parcel, the platform provides a downloadable summary linking the reported yield input, the applied carbon factors, and the resulting CO$_2$e estimate with uncertainty bounds.
Figures~\ref{fig:satellite_service} and~\ref{fig:representations} illustrate the map-based parcel inspection workflow and the paired NDVI/RGB evidence views.

\subsection{Supplementary engagement tool: travel emissions calculator}
The platform also includes a small calculator to communicate travel-related emissions to end users. It estimates annual emissions for plane, car, motorbike, bus, and train travel, and compares totals against national and global averages. This feature is not part of the MRV pipeline; it is included as a supplementary tool to help users contextualize the scale of emissions relative to biomass CO$_2$e figures.

\section{Carbon Accounting Assumptions and Uncertainty}
\label{sec:assumptions}

A central design objective of the CARBONARA platform is methodological transparency in carbon accounting. To avoid over-crediting and to ensure compatibility with emerging certification expectations, we explicitly define the scope of accounting, the sources of uncertainty, and the conservative assumptions embedded in the MRV pipeline.

\subsection{Accounting scope and boundaries}
The platform quantifies \emph{gross above-ground biomass carbon} stored in harvested hemp stalks. The accounting boundary intentionally excludes (i) soil organic carbon changes, (ii) upstream and downstream life-cycle emissions such as fertilizer production, machinery use, transport, and processing, and (iii) potential substitution effects of hemp-derived products. As a result, reported values represent carbon stored in biomass at harvest, not net greenhouse gas removal. This narrow scope is chosen to maximize verifiability and reduce methodological ambiguity, while remaining compatible with complementary soil carbon MRV approaches.

\subsection{Sources of uncertainty}
Several sources of uncertainty affect field-level biomass carbon estimates. First, straw yield varies across cultivars, climatic conditions, and management practices. Second, reported yields may differ in moisture content, requiring normalization to dry matter. Third, literature-based carbon fractions of fibre, shive, and dust components represent averaged values and may not capture local variability. Fourth, NDVI-based plausibility checks are subject to saturation in dense canopies and to noise from mixed pixels at parcel boundaries. Finally, data gaps caused by persistent cloud cover introduce temporal uncertainty in optical satellite observations.

\subsection{Conservative design choices}
To address these uncertainties, the platform applies conservative design principles throughout the MRV pipeline. Carbon estimates are reported with uncertainty bounds rather than single-point values. When satellite evidence is insufficient or inconsistent with reported yields, parcels are temporarily marked as \emph{verification pending} instead of being credited. This state delays issuance but does not penalize farmers, as valid ground evidence or subsequent imagery can still support verification. Yield inputs are capped within plausible ranges derived from regional statistics and literature to prevent overestimation. These choices prioritize credibility and auditability over maximal credit issuance.

\subsection{Complementarity with soil MRV}
While soil carbon sequestration remains a critical component of agricultural climate mitigation, it poses challenges related to spatial heterogeneity, sampling intensity, and long-term permanence. Biomass-based MRV offers a complementary pathway by providing short-term, harvest-aligned carbon accounting with frequent parcel-level verification. In practice, the same field may participate simultaneously in a soil MRV program and in the CARBONARA biomass MRV pipeline, enabling more comprehensive farm-level carbon reporting without methodological overlap.

\section{Discussion \& Future Work}
Our primary objective is trust in claimed removals. We therefore restrict MRV to registered fields and pair satellite evidence with a transparent stalk-carbon methodology.

\subsection{Limitations and conservativeness}
The current system estimates only stalk biomass carbon. Soil carbon changes, though important, are excluded due to high variability and monitoring difficulty; upstream/downstream life-cycle emissions (fertilizer, machinery, processing) are also excluded. Reported values are thus \emph{gross biomass carbon storage}, not net removal. Our design is intentionally conservative: when evidence is insufficient we defer verification rather than infer yields from weak signals.

\subsection{Cloudy-season robustness and SAR integration}
Reliance on optical imagery (NDVI, RGB) reduces reliability in regions with frequent cloud cover, haze, or prolonged rainy seasons. A clear next step is integrating Synthetic Aperture Radar (SAR) (e.g., Sentinel-1) as an all-weather complement for crop presence and structure proxies. In addition, structured ground evidence (geotagged photos, weighbridge tickets, signed declarations) can be systematically used for cross-validation during data-sparse periods to minimize time spent in \emph{verification pending} while maintaining MRV integrity.

\subsection{Field validation and NDVI--yield calibration}
At present, carbon estimates rely on published relationships between hemp stalk yields and carbon fractions \cite{ref20}. To strengthen methodological transparency, we plan systematic field validation: establishing sample plots in representative hemp fields, performing destructive biomass harvests at key growth stages, and pairing these measurements with NDVI time series from our satellite pipeline. Following approaches used for crop yield/biomass estimation \cite{ref5,ref7}, we will fit regression models linking NDVI-derived metrics (e.g., peak NDVI, integral over the season) to measured stalk dry-matter yield. These site-specific models can refine per-hectare carbon estimates and support clearer uncertainty quantification.

\subsection{Complementarity with soil MRV and climate frameworks}
Our focus on above-ground biomass carbon makes CARBONARA complementary to soil MRV frameworks, rather than a replacement. Soil MRV methodologies \cite{ref10} support accounting of long-term changes in soil carbon stocks but face temporal and spatial sampling constraints. By contrast, our platform delivers frequent, parcel-level confirmation of crop presence, phenology, and harvested stalk biomass. In practice, a farmer could enroll the same field in a soil MRV program while using CARBONARA to document biomass removals and crop management, contributing to more holistic farm-level accounts.

From a policy perspective, our design aims to align with transparency and auditable evidence principles in emerging carbon removal certification approaches. Parcel-level monitoring, explicit uncertainty bounds, and conservative issuance thresholds provide a practical foundation for integration into broader climate accounting and market mechanisms (including voluntary carbon markets and as a possible pathway for alignment with future compliance-oriented mechanisms, e.g., UNFCCC Article 6.4).

\section{Conclusion}
We presented a satellite-enabled MRV platform for hemp with a clear focus on biomass (stalk) carbon. Weekly monitoring provides visual and NDVI evidence of crop presence and growth. At harvest, straw yield converts to stored carbon using literature-backed carbon fractions of stalk components, producing per-field and aggregate CO$_2$e figures consistent with independent studies and EC guidance. This pragmatic, transparent approach supports investor confidence and scalable, nature-based carbon storage.

\section*{Acknowledgment}
This work was supported by the Science Grant Agency -- project VEGA 1/0300/25. Satellite imagery was provided through a grant from the European Space Agency under grant number PP0090759 \cite{ref19}. We thank the Slovak Hemp Association (HEMPSKA) and the hemp farm HEMPBONA (Slovakia) for collaboration and practical feedback during the pilot deployment.


\begin{thebibliography}{00}

\bibitem{ref1}
J.~S.~V. Sebastian et al., ``Hemp Agronomy: Current Advances, Questions, Challenges, and Opportunities,''
\emph{Agronomy}, vol.~13, no.~2, 2023.

\bibitem{ref2}
G.~Kaur and R.~Kander, ``The Sustainability of Industrial Hemp,''
\emph{Sustainability}, vol.~15, no.~8, 2023.

\bibitem{ref3}
Textile Exchange, ``Growing Hemp for the Future,'' Jul.~2023.

\bibitem{ref4}
European Commission, ``Hemp,'' accessed Mar.~27, 2024. [Online]. Available:
\url{https://agriculture.ec.europa.eu/farming/crop-productions-and-plant-based-products/hemp_en}

\bibitem{ref18}
Planet, ``Get started with Planet (Planet API),'' accessed Apr.~03, 2024. [Online]. Available:
\url{https://www.planet.com/get-started/}

\bibitem{ref5}
E.~Panek and D.~Gozdowski, ``Relationship between MODIS Derived NDVI and Yield of Cereals for Selected European Countries,''
\emph{Agronomy}, vol.~11, no.~2, 2021.

\bibitem{ref6}
N.~Lang, W.~Jetz, K.~Schindler, and J.~D. Wegner, ``A high-resolution canopy height model of the Earth,''
arXiv:2204.08322, 2022. [Online]. Available: \url{https://arxiv.org/abs/2204.08322}

\bibitem{ref7}
B.~Zhang et al., ``Application of Synthetic NDVI Time Series Blended from Landsat and MODIS Data for Grassland Biomass Estimation,''
\emph{Remote Sensing}, vol.~8, no.~1, 2015.

\bibitem{ref20}
N.~de~Beus, M.~Stratmann, and M.~Carus, ``Carbon Storage in Hemp and Wood Raw Materials for Construction Materials,''
nova-Institut, Final report, 06--2023.

\bibitem{ref11}
N.~Danilova et al., ``Estimation of greenhouse gas emissions during the cultivation of industrial hemp in different temperature regimes,''
\emph{E3S Web of Conferences}, vol.~463, 2023.

\bibitem{ref13}
Boomitra, ``Boomitra --- Carbon Removal,'' accessed Mar.~07, 2024. [Online]. Available:
\url{https://boomitra.com/}

\bibitem{ref14}
Agreena, ``Agreena --- for sustainable and profitable farming,'' accessed Mar.~07, 2024. [Online]. Available:
\url{https://agreena.com/}

\bibitem{ref15}
Puro.earth, ``Standard and registry for engineered carbon removal,'' accessed Mar.~07, 2024. [Online]. Available:
\url{https://puro.earth/}

\bibitem{ref12}
Marvic Project, ``MRV frameworks aligned with EU carbon removal certification,'' accessed Mar.~06, 2024. [Online]. Available:
\url{https://www.project-marvic.eu/}

\bibitem{ref16}
Hemp Carbon Standard, ``Hemp Carbon Standard,'' accessed Mar.~07, 2024. [Online]. Available:
\url{https://hempcarbonstandard.org/}

\bibitem{ref17}
HEMPSKA, ``Slovak Hemp Association,'' accessed Mar.~06, 2024. [Online]. Available:
\url{https://hempska.org/}

\bibitem{ref8}
R.~Mourad et al., ``Assessment of Leaf Area Index Models Using Harmonized Landsat and Sentinel-2 Surface Reflectance Data over a Semi-Arid Irrigated Landscape,''
\emph{Remote Sensing}, vol.~12, no.~19, 2020.

\bibitem{ref22}
R.~Dubayah et al., ``The Global Ecosystem Dynamics Investigation: High-resolution laser ranging of the Earth's forests and topography,''
\emph{Science of Remote Sensing}, vol.~1, p.~100002, 2020.

\bibitem{ref21}
F.~Gao, J.~Masek, M.~Schwaller, and F.~Hall, ``On the blending of the Landsat and MODIS surface reflectance: predicting daily Landsat surface reflectance,''
\emph{IEEE Transactions on Geoscience and Remote Sensing}, vol.~44, no.~8, pp.~2207--2218, 2006, doi:10.1109/TGRS.2006.872081.

\bibitem{ref9}
P.~P. Rhyma et al., ``Integration of NDVI and SAVI for vegetation delineation,''
\emph{Remote Sensing Applications: Society and Environment}, vol.~17, 2020.

\bibitem{ref10}
P.~Smith et al., ``How to measure, report and verify soil carbon change to realize the potential of soil carbon sequestration for atmospheric greenhouse gas removal,''
\emph{Global Change Biology}, vol.~26, no.~1, pp.~219--241, 2020.

\bibitem{ref19}
European Space Agency, ``European Space Agency (ESA),'' accessed Apr.~07, 2024. [Online]. Available:
\url{https://www.esa.int/}

\end{thebibliography}
\end{document}